\documentclass[
aps,%
11pt,%
final,%
notitlepage,%
oneside,%
onecolumn,%
nobibnotes,%
nofootinbib,%
superscriptaddress,%
noshowpacs]%
{revtex4-2}
\usepackage{multirow}
\usepackage{booktabs}
\usepackage{graphicx}
\usepackage{color}
\usepackage{orcidlink}
\usepackage{hyperref}%
\usepackage[normalem]{ulem}

\begin{document}

\noindent\small{{\it ISSN 1063-7729, Astronomy Reports, 2026, Vol. 70, No. 12, pp. 1550–1555.} \\© {\it Pleiades Publishing, Ltd., 2026}}
\bigskip\bigskip \hrule\smallskip\hrule
\vspace{10mm}


\title{FAST OPTICAL TRANSIENTS FROM NON-EXPLOSIVE DOUBLE WHITE-DWARF MERGERS \footnote{Paper presented at the Sixth Zeldovich meeting, an international conference in honor of Ya. B. Zeldovich held in Pescara, Italy on July 13--17, 2023. Published by the recommendation of the special editors: R. Ruffini and G. V. Vereshchagin.}}

\author{\bf \copyright $\:$  2026.
\quad \firstname{M.~M.}~\surname{Ridha~Fathima}~\orcidlink{0000-0002-6118-8129}}%
\email{mhdrhf@unife.it}
\affiliation{Dipartimento di Fisica e Scienze della Terra, Universit\`a degli Studi di Ferrara, Via Saragat 1, 44122 Ferrara, Italy}
\affiliation{ICRANet, Piazza della Repubblica 10, 65122 Pescara, Italy}

\author{\bf \firstname{Alexandre~M.R.}~\surname{Almeida}~\orcidlink{0000-0003-4227-2250}}
\affiliation{Núcleo de Astrofísica e Cosmologia (Cosmo-Ufes) \& Departamento de Física, Universidade Federal do Espírito Santo, Av. Fernando Ferrari 514,  29075--910, Vitória, ES, Brazil}

\author{{\bf \firstname{Megha}~\surname{Das}}~\orcidlink{0009-0002-6229-7762}}
\affiliation{Dipartimento di Fisica e Scienze della Terra, Universit\`a degli Studi di Ferrara, Via Saragat 1, 44122 Ferrara, Italy}
\affiliation{Dipartimento di Fisica e Astronomia “Augusto Righi” – DIFA, Alma Mater Studiorum – Università di Bologna, Via Zamboni 33, 40126 Bologna, Italy}

\author{\bf \firstname{Mattia}~\surname{Bulla}~\orcidlink{0000-0002-8255-5127}}
\affiliation{Dipartimento di Fisica e Scienze della Terra, Universit\`a degli Studi di Ferrara, Via Saragat 1, 44122 Ferrara, Italy}
\affiliation{INAF - Osservatorio Astronomico d’Abruzzo, via Mentore Maggini snc, 64100 Teramo, Italy}
\affiliation{INFN - Sezione di Ferrara, Via Saragat 1, 44122 Ferrara, Italy}

\author{\bf \firstname{Jaziel~G.}~\surname{Coelho}~\orcidlink{0000-0001-9386-1042}}
\affiliation{Núcleo de Astrofísica e Cosmologia (Cosmo-Ufes) \& Departamento de Física, Universidade Federal do Espírito Santo, Av. Fernando Ferrari 514,  29075--910, Vitória, ES, Brazil}

\author{\bf \firstname{Cristiano}~\surname{Guidorzi}~\orcidlink{0000-0001-6869-0835}}
\affiliation{Dipartimento di Fisica e Scienze della Terra, Universit\`a degli Studi di Ferrara, Via Saragat 1, 44122 Ferrara, Italy}
\affiliation{INAF - Osservatorio di Astrofisica e Scienza dello Spazio di Bologna, Via Piero Gobetti 101, 40129 Bologna, Italy}
\affiliation{INFN - Sezione di Ferrara, Via Saragat 1, 44122 Ferrara, Italy}

\author{\bf \firstname{J.~A.}~\surname{Rueda}~\orcidlink{0000-0003-4904-0014}}
\affiliation{ICRANet, Piazza della Repubblica 10, 65122 Pescara, Italy}
\affiliation{Dipartimento di Fisica e Scienze della Terra, Universit\`a degli Studi di Ferrara, Via Saragat 1, 44122 Ferrara, Italy}
\affiliation{ICRANet-Ferrara, Dipartimento di Fisica e Scienze della Terra, Universit\`a degli Studi di Ferrara, Via Saragat 1, 44122 Ferrara, Italy}

\begin{abstract}

\centerline{\footnotesize Received September 14, 2026; Revised September 30, 2026; Accepted October 1, 2026}\bigskip\bigskip\bigskip

Following a double white dwarf (DWD) non-explosive merger, there are three possible post-merger central remnants: 1) a stable sub-Chandrasekhar WD; 2) a rapidly rotating super-Chandrasekhar WD; 3) a neutron star (NS). We here focus on the latter case. Even if non-explosive, matter is ejected during the final merger phase, producing a post-merger transient powered by cooling and energy injected from the central newborn NS via magnetic dipole radiation, which depends on the dipole factor $D = B_d^2/P_0^4$, with $B_d$ and $P_0$ being the surface magnetic field strength and initial rotation period. Observations of these transients will provide direct evidence of non-explosive DWD mergers, characterize the remnants and progenitor parameters, and constrain the fraction of explosive versus non-explosive mergers. In this paper, we discuss the developments in our previous estimates of this class of thermal transients arising from non-explosive DWD mergers that leave a WD remnant and an NS remnant. We improve our previous lightcurve simulations \cite{2026JHEAp..5300600R} in the photometric bands of the Legacy Survey of Space and Time (LSST) and the Zwicky Transient Facility (ZTF), accounting for their photon-counting nature. We find peak magnitudes to $M_{{\rm peak, LSST-}g} = [-19.5,-12.7]$ and the characteristic timescale $t_c = 0.5$--$11.5$ days, for dipole factor in the range $\log D= [24,40]$.


\textbf{DOI:} 10.1134/S1063772926701404

\end{abstract}

\maketitle

\section{Introduction}

Double white-dwarf (DWD) mergers are considered one of the channels in which Type Ia supernovae are produced. Meanwhile, there is growing evidence of massive and magnetic white dwarfs (WDs) that could be remnants of DWD  mergers \cite{2022ApJ...941...28S, 2025ApJ...990...62K, 2026A&A...712A.230D}. This raises the corollary question: Do transients arise during such non-explosive mergers, powered by the remnants?

In \cite{2023ApJ...958..134S,2026JHEAp..5300600R}, a new class of optical transients from the merger of DWDs was predicted. The dynamical ejecta from the merger is heated by the remnant massive WD or neutron star (NS). When the remnant is a WD, the ejecta is mainly heated by the fallback accretion  \cite{2023ApJ...958..134S}, which in that case is more powerful than a typical magnetic braking energy injection in the early times \cite{2019JCAP...03..044R}. 
In the case of an NS remnant, the spindown radiation is much more intense than for a WD; hence, it dominates the energy injection. The latter can be characterized by the magnetic dipole factor, defined as $D = B_d^2/P_0^4$, with $B_d$ and $P_0$ being the surface magnetic field strength and initial rotation period of the newborn NS \cite{2026JHEAp..5300600R}. We present the observational variety of these post-merger transients in terms of the dipole factor value.

We refer to Ref. \cite{2026JHEAp..5300600R} for details on the theoretical model. We adopt $0.001 M_\odot$ of ejecta with a power-law density profile, whose layers expand self-similarly at a constant velocity of $10^8$--$10^{9}$ cm s$^{-1}$. We evaluated the thermal transient by numerically integrating the energy-balance equations, accounting for cooling and heating sources and the opacity of the expanding matter. We have focused on the optical regime. We obtained fast ($t_{\rm peak} = 0.2$--$5.4$ days), faint transients ($M_{\rm peak} = [-14.6,-7.7]$ in the LSST-$g$ band), and with our current telescope sensitivities and surveys like the LSST and the ZTF, only the brightest cases corresponding to fast-rotating, highly magnetic remnants could be detected \cite{2026JHEAp..5300600R}. 

In this proceeding article, we present improved absolute magnitude estimates that account for the photon-counting nature of LSST and ZTF. This yields a brighter transient with $M_{\rm peak} = [-19.5,-12.3]$ in the LSST-$g$ band, while the temporal properties remain the same. We place this new class of transients among observed ZTF transients.

\section{Observables of the transient}

For a photon counter like the LSST and the ZTF\footnote{https://svo2.cab.inta-csic.es/theory/fps/index.php~.}, the magnitude in a band of width $(\nu_1, \nu_2)$ and corresponding transmission function of $S_\nu$ is given by\footnote{https://www.astro.ljmu.ac.uk/~ikb/research/mags-fluxes/~.},
\begin{equation}\label{eqn:conversion}
    M_{\rm band}(t,z) = -2.5 \log \left( \frac{1}{4\pi d_L^2} \frac{\int_{\nu_1}^{\nu_2} L_{\nu}(t) S_\nu \nu^{-1} d \nu}{\int_{\nu_1}^{\nu_2} S_\nu \nu^{-1} d\nu} \right) - 48.6\,.
\end{equation}

We set the luminosity distance to $d_L(z) = 10$ pc to obtain the absolute magnitude. 

\begin{figure*}[ht]
    \centering
    \includegraphics[scale=0.38]{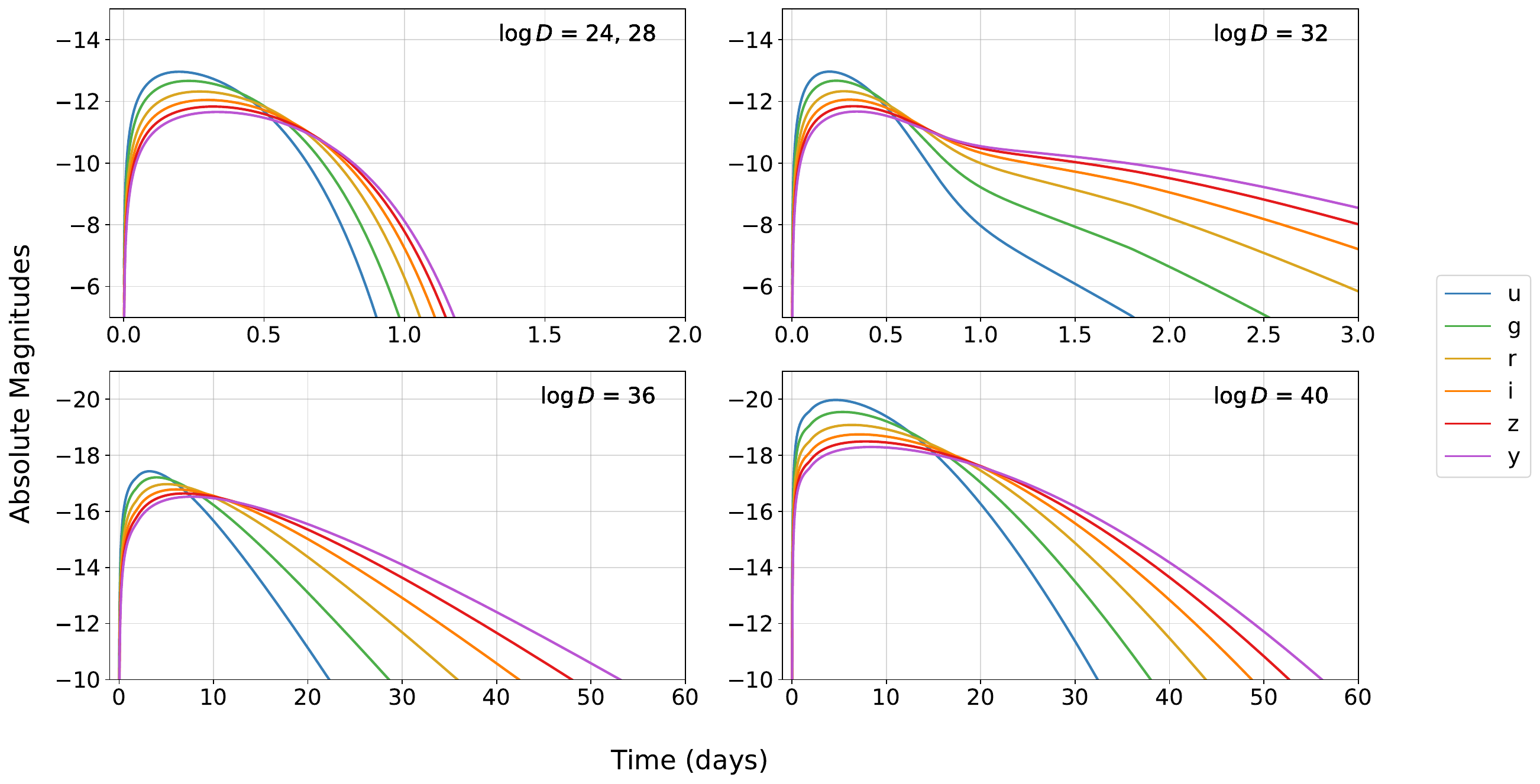}
    \caption{A grid of DWD merger transients powered by an NS remnant with varying magnetic fields and rotations. The lightcurves, in absolute magnitudes, are simulated in the LSST \textit{ugrizy} bands. The configurations with $\log D = 24$ and $28$ produce similar lightcurves and are therefore presented together. The configurations with $\log D = 36$ show a slight variation in the decay time. Here, we show the fastest case.} 
    \label{fig:NS-lightcurve}
\end{figure*}

\begin{figure*}
    \centering
    \includegraphics[scale=0.5]{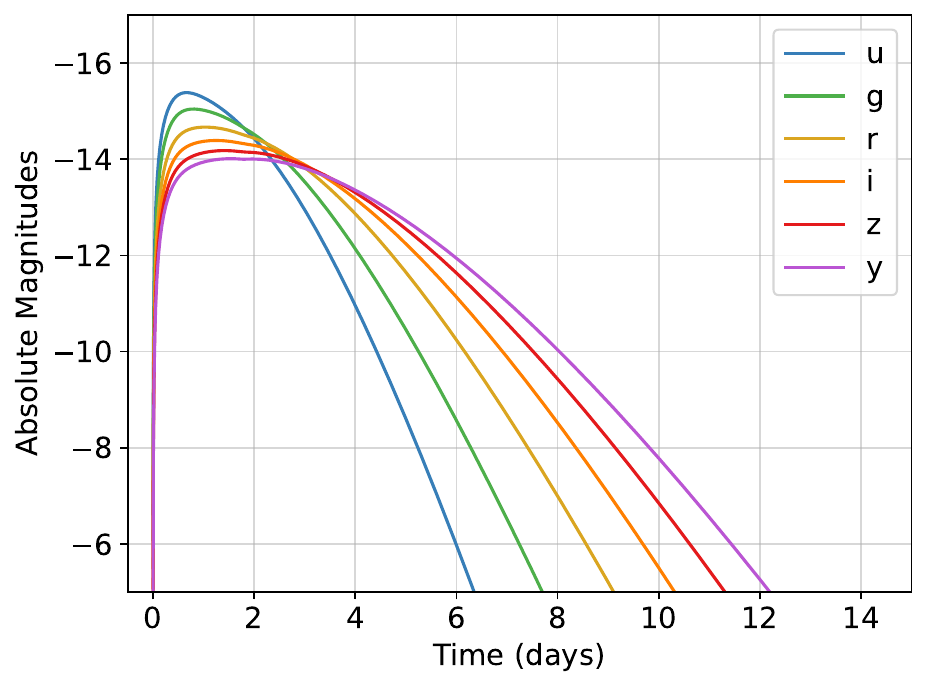}
    \caption{Lightcurve of the optical transient powered by fallback accretion onto a central WD left by a DWD merger \cite{2023ApJ...958..134S}).}
    \label{fig:WD-lightcurve}
\end{figure*}

The characteristic timescale of the observable transient is defined as the duration above half-peak flux, i.e., $t_c = \Delta t (M \leq M_{\rm peak} + 0.75)$. Since the lightcurve has a rising and a decaying part (see Fig. \ref{fig:NS-lightcurve}), there are two times leading to half-peak flux, one before and one after the peak flux time, say $t_{h1} < t_{\rm peak}$ and $t_{h2} > t_{\rm peak}$. Thus, the characteristic duration is the sum of the rise and decay time intervals: $t_c = \Delta t_{\rm rise} + \Delta t_{\rm decay}$, where $\Delta t_{\rm rise} = t_{\rm peak}-t_{h1}$ and $\Delta t_{\rm decay} = t_{h2}-t_{\rm peak}$. 
Figure \ref{fig:NS-lightcurve} shows the lightcurves of the class of transients powered by an NS with $\log D = 24$--$36$, and the metrics of the most luminous case corresponding to $\log D = 40$ are presented in Table \ref{tab:rates_NS_14_-3_LSST}. Figure \ref{fig:WD-lightcurve} shows the gap transient powered by a WD remnant, and Table \ref{tab:rates_WD_LSST_ZTF_resub} presents the corresponding metrics.

\begin{figure*}
    \centering
    \includegraphics[scale=0.45]{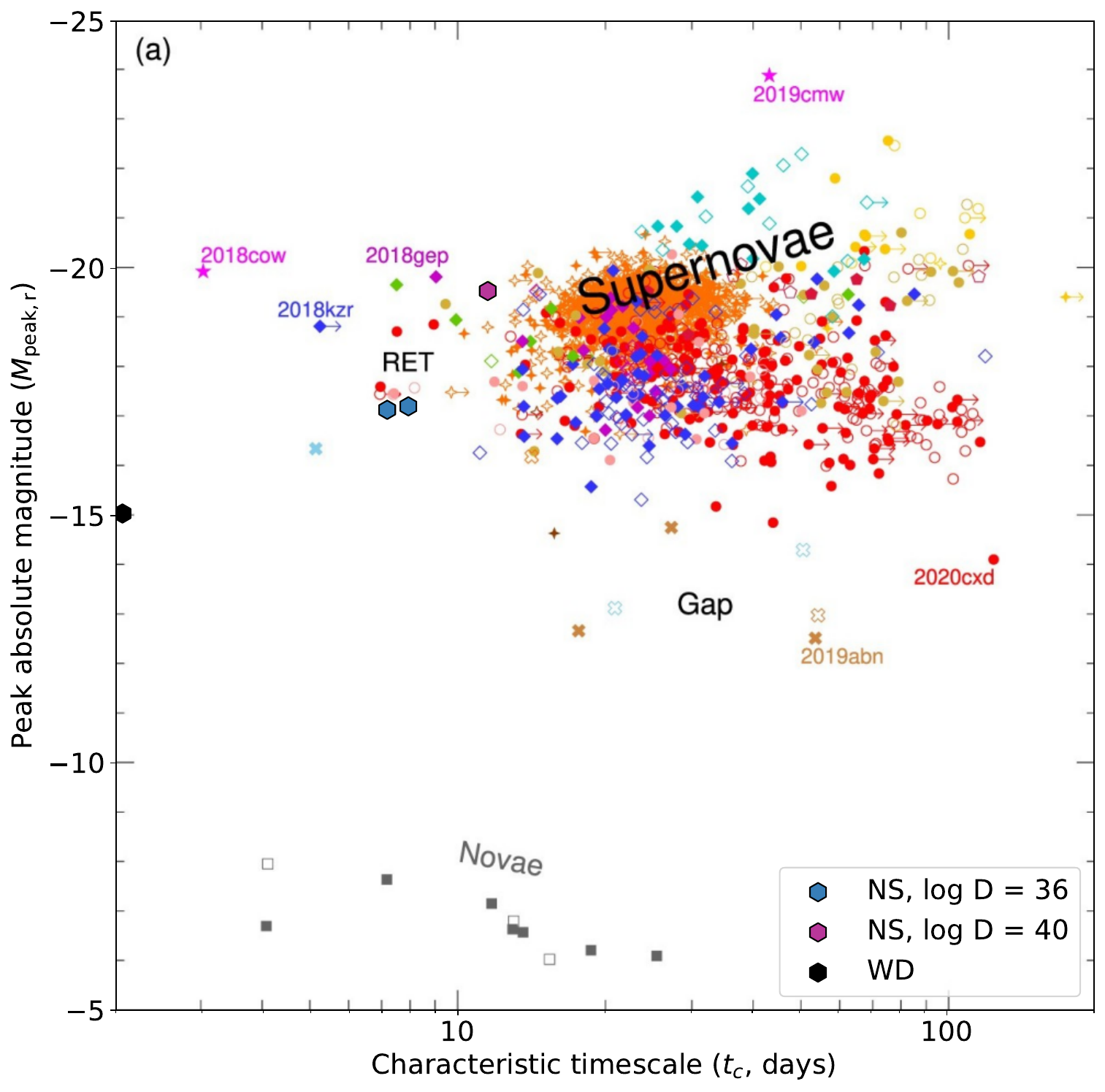}
    \caption{Peak absolute magnitude in ZTF-$r$ band and characteristic timescale of the transient class estimated in this paper, compared to the transients observed by the ZTF. The values are super-imposed onto Figure 7a from \cite{2020ApJ...904...35P}).}
    \label{fig:Perley-overlay}
\end{figure*}

We want to compare these transients with those already observed. For this scope, we use the ZTF transients diagram presented by \cite{2020ApJ...904...35P} (Figure \ref{fig:Perley-overlay}), which shows the peak magnitude versus the characteristic time scale in the $r$-band of ZTF. We projected our transients onto that diagram. The plot uses the ZTF-$r$ band, while our transients peak brightest in the $g$-band. Therefore, Table \ref{tab:rates_NS_D_g_LSST_ZTF} provides the upper limits on the observables of our transients. For the purpose of comparison with Figure \ref{fig:Perley-overlay}, we also provide $r$-band observables for the transients in Table \ref{tab:rates_NS_D_r_LSST_ZTF}.

Figure \ref{fig:Perley-overlay} shows that the transients powered by NS with $\log D \gtrsim 36$ are observable, falling in the class of rapidly evolving transients (RETs, $t_c < 10$ days). Other NS-powered transients are too rapid ($t_c \leq 2$ days) to be observed and are absent in the ranges presented in the plot. The transient powered by only fallback accretion onto the WD barely falls on the duration-luminosity plane. 

\section{Discussion}

Figure \ref{fig:Perley-overlay} opens up an interesting discussion that these transients might have already been detected. For example, it turns out that the transients with $\log D = 36$ share the same region in the peak magnitude-characteristic duration diagram with some extreme cases of Type II and IIb supernovae. The closeness of the $\log D = 40$ transient to FBOTs is also noteworthy. Indeed, the transient colour evolution starts blue ($g - r \sim -1$), transitioning to red at $\sim 15$ days for $\log D = 40$, and at earlier times for lower dipole factors. DWD mergers as progenitors to FBOTs were previously proposed in \cite{2019MNRAS.487.5618L}. We have preliminarily compared the model lightcurves with a set of observed FBOTs from \cite{2023ApJ...949..120H}, but our transient appears to decline faster. Since a brighter transient leads to a larger detection horizon, we need to consider the cosmological effects to accurately determine the maximum redshift for detection and the detection rate. We will address this in a forthcoming work.

At this stage, we cannot conclusively say that some of the observed rapidly evolving transients and the sub-class of fast blue optical transients (FBOTs) are powered by DWD mergers  \cite{2023ApJ...958..134S, 2026JHEAp..5300600R}. However, the commonality of some observational properties warrants a source-by-source systematic analysis program. To do that, we must simulate DWD merger spectra (M. Das, in preparation), as well as the possible complementary late-time multiwavelength emission (e.g., X-rays), to help disentangle them from other transient types.


\section*{Funding}

This work was supported by CAPES and the Universidade Federal do Espírito Santo. R. F. M. M. thanks the University Gabriele d'Annunzio for the financial support for the Cycle XL PhD scholarship (2024--2027).
J. G. C. is grateful for the support of FAPES (1020/2022, 1081/2022, 976/2022, 332/2023), CNPq (311758/2021-5, 306018/2025-0), and FAPESP (grant No. 2021/01089-1). M. B. acknowledges the Department of Physics and Earth Science of the University of Ferrara for the financial support through the FIRD 2024 grant.
This research has received funding from the European Union's Horizon Europe research and innovation programme under the Marie Skłodowska-Curie COFUND Action FutureData4EU (Grant Agreement No. 101126733). Views and opinions expressed are however those of the author(s) only and do not necessarily reflect those of the European Union or the European Research Executive Agency (REA). Neither the European Union nor the REA can be held responsible for them.

\clearpage
\bibliography{references}
\bibliographystyle{apsrev}

\clearpage

\section*{Figures \& Tables}

\begin{table*}[ht]
\centering
\caption{Lightcurve metrics for an NS central remnant with $B_d = 10^{14}$ G and $P_0 = 1$ ms, which correspond to the maximum dipole factor examined here, $\log D = 40$. In the LSST $ugrizy$ bands, we provide the magnitude and time at peak, rise and decay times corresponding to half peak flux, horizon and detection rate upper limits as described in Section 4 of \cite{2026JHEAp..5300600R}}
\label{tab:rates_NS_14_-3_LSST}
\begin{tabular}{lrrrrrrrr}
\toprule
Bands & u & g & r & i & z & y \\
$m_{\rm lim}$ (mag) & 23.9 & 25.0 & 24.7 & 24.0 & 23.3 & 22.1 \\ 
\midrule
\midrule
$M_{\rm peak}$ (mag) & -20.0 & -19.5 & -19.1 & -18.7 & -18.5 & -18.3 \\
$t_{\rm peak}$ (days) & 4.7 & 5.4 & 6.3 & 7.1 & 7.8 & 8.4 \\
$\Delta t_{\rm rise}$ (days) & 3.7 & 4.2 & 5.0 & 5.6 & 6.0 & 6.5 \\
$\Delta t_{\rm decay}$ (days) & 6.1 & 7.3 & 8.8 & 10.1 & 11.1 & 12.0 \\
\bottomrule
\end{tabular}
\end{table*}

\begin{table*}[ht]
\centering
\caption{Lightcurve metrics for an NS-powered transient in the LSST and the ZTF $g$ band for selected values of the dipole factor ($\log D$) in Figure \ref{fig:NS-lightcurve}.}
\label{tab:rates_NS_D_g_LSST_ZTF}
\begin{tabular}{lrrrr|rrrr}
\toprule
Survey ($m_{g, \rm lim}$) & \multicolumn{4}{c|}{LSST ($25.0$ mag)} & \multicolumn{4}{c}{ZTF ($20.8$ mag)} \\
\midrule
$\log D$ & 24 & 32 & 36 & 40 & 24 & 32 & 36 & 40 \\
\midrule
\midrule
$M_{\rm peak}$ (mag) & -12.7 & -12.7 & -17.2 & -19.5 & -13.0 & -13.0 & -17.4 & -20.0 \\
$t_{\rm peak}$ (days) & 0.2 & 0.2 & 4.0 & 5.4 & 0.2 & 0.2 & 3.2 & 4.7 \\
$\Delta t_{\rm rise}$ (days) & 0.2 & 0.2 & 2.9 & 4.2 & 0.1 & 0.1 & 2.3 & 3.7 \\
$\Delta t_{\rm decay}$ (days) & 0.3 & 0.3 & 5.1 & 7.3 & 0.2 & 0.2 & 3.9 & 6.1 \\
\bottomrule
\end{tabular}
\end{table*}

\begin{table*}[ht]
\centering
\caption{Lightcurve metrics for an NS-powered transient in the LSST and the ZTF $r$ band for selected values of the dipole factor ($\log D$) in Figure \ref{fig:NS-lightcurve}. Provided for comparison with Figure \ref{fig:Perley-overlay}, refer Table \ref{tab:rates_NS_D_g_LSST_ZTF} for uppermost limits.}
\label{tab:rates_NS_D_r_LSST_ZTF}
\begin{tabular}{lrrrr|rrrr}
\toprule
Survey ($m_{r, \rm lim}$) & \multicolumn{4}{c|}{LSST ($24.7$ mag)} & \multicolumn{4}{c}{ZTF ($20.6$ mag)} \\
\midrule
$\log D$ & 24 & 32 & 36 & 40 & 24 & 32 & 36 & 40 \\
\midrule
\midrule
$M_{\rm peak}$ (mag) & -12.3 & -12.3 & -17.0 & -19.1 & -12.7 & -12.7 & -17.2 & -19.5 \\
$t_{\rm peak}$ (days) & 0.3 & 0.3 & 5.1 & 6.3 & 0.2 & 0.2 & 4.0 & 5.4 \\
$\Delta t_{\rm rise}$ (days) & 0.2 & 0.2 & 3.6 & 5.0 & 0.2 & 0.2 & 2.9 & 4.2 \\
$\Delta t_{\rm decay}$ (days) & 0.3 & 0.3 & 6.6 & 8.8 & 0.3 & 0.3 & 5.1 & 7.3 \\
\bottomrule
\end{tabular}
\end{table*}

\begin{table*}[ht]
\centering
\caption{Lightcurve metrics for a transient powered by fallback accretion onto a central WD.}
\label{tab:rates_WD_LSST_ZTF_resub}
\begin{tabular}{lrrr|rrr}
\toprule
Survey & \multicolumn{3}{c|}{LSST} & \multicolumn{3}{c}{ZTF} \\
\midrule
Band & g & r & i & g & r & i \\
$m_{\rm lim}$ (mag) & 25.0 & 24.7 & 24.0 & 20.8 & 20.6 & 19.9 \\
\midrule
\midrule
$M_{\rm peak}$ (mag) & -15.0 & -14.7 & -14.4 & -15.4 & -15.0 & -14.7 \\
$t_{\rm peak}$ (days) & 0.8 & 1.0 & 1.2 & 0.7 & 0.8 & 1.0 \\
$\Delta t_{\rm rise}$ (days) & 0.6 & 0.8 & 1.0 & 0.5 & 0.6 & 0.8 \\
$\Delta t_{\rm decay}$ (days) & 1.5 & 1.9 & 2.1 & 1.1 & 1.5 & 1.9 \\
\bottomrule
\end{tabular}
\end{table*}

\end{document}